\documentclass[aps,pre,reprint,superscriptaddress,longbibliography,floatfix]{revtex4-2}
\usepackage[T1]{fontenc}
\usepackage{lmodern,microtype}
\usepackage{amsmath,amssymb,mathrsfs,mathtools,graphicx,booktabs,xcolor}
\usepackage[hidelinks]{hyperref}
\graphicspath{{figures/}}

\newcommand{\Tr}{\operatorname{Tr}}
\newcommand{\X}{\mathcal{X}}
\newcommand{\rhopi}{\rho_\pi}

\newcommand{\ket}[1]{|#1\rangle}
\newcommand{\braket}[2]{\langle #1|#2\rangle}
\newcommand{\bra}[1]{\langle #1|}
\begin{document}
\title{Echoes of the Past: Two Modes of Collapse in Quantum Statistical Complexity}
\author{Rishi Sundar}
\email{rishi.sundar@postgrad.manchester.ac.uk}
\affiliation{Department of Physics \& Astronomy, University of Manchester, Manchester M13 9PL, United Kingdom}
\affiliation{Centre for Quantum Science and Engineering, University of Manchester, Manchester M13 9PL, United Kingdom}
\author{Jade Reaper}
\affiliation{Department of Physics \& Astronomy, University of Manchester, Manchester M13 9PL, United Kingdom}
\affiliation{Centre for Quantum Science and Engineering, University of Manchester, Manchester M13 9PL, United Kingdom}
\author{Bryony Cluskey}
\affiliation{Department of Physics \& Astronomy, University of Manchester, Manchester M13 9PL, United Kingdom}
\author{Thomas J. Elliott}
\email{physics@tjelliott.net}
\affiliation{Department of Physics \& Astronomy, University of Manchester, Manchester M13 9PL, United Kingdom}
\affiliation{Department of Mathematics, University of Manchester, Manchester M13 9PL, United Kingdom}
\affiliation{Centre for Quantum Science and Engineering, University of Manchester, Manchester M13 9PL, United Kingdom}
\date{\today}
\begin{abstract}
Can two stochastic processes look almost identical, yet require radically different amounts of memory to reproduce exactly? Classical models can exhibit such behaviour, with their internal memory requirements changing abruptly even when the probabilities of all finite observations vary smoothly. Quantum models have appeared to smooth these discontinuities, representing increasingly similar future statistics using increasingly overlapping memories. Here we show that this intuition is not generally correct, and explain why, by identifying two distinct modes of collapse. In one, information about the past ceases to affect future observations. In the other, it still affects them, but the difference is visible only over increasingly long timescales. While the former permits a smooth reduction in quantum memory, the latter forces discontinuities even in optimal quantum models. We construct discontinuities of arbitrarily large size, including processes whose every fixed-length output distribution approaches that of a fair coin while the minimum quantum memory required for exact generation grows without bound.
\end{abstract}

\maketitle

\section{Introduction}
A fair coin is unpredictable, but its future needs no information about its past. A patterned sequence may be easier to predict, yet require us to remember where we are in the pattern. The information a model needs to retain from the past, rather than the randomness of the next output alone, provides a measure of structure in stochastic dynamics \cite{crutchfield1989inferring,shalizi2001computational,crutchfield2012between}. Related questions arise in stochastic modelling \cite{norris1998markov,vankampen2007stochastic}, observed time series \cite{kantz2003nonlinear}, molecular trajectories \cite{noe2009constructing,prinz2011markov,pande2010everything}, and regime-switching models \cite{hamilton1989a}.

We can identify what a model needs to remember by grouping together pasts that give the same probabilities for every possible future. These groups are the \emph{predictive states}, sometimes referred to as causal states~\cite{crutchfield1989inferring}. Their stationary Shannon entropy defines the classical statistical complexity $C_\mu$ \cite{shalizi2001computational}. As a process is varied, two distinct predictive states can abruptly become equivalent, and the memory required to distinguish them falls discontinuously, even though the probabilities of finite observation sequences may not show any corresponding discontinuity~\cite{lohr2009properties,riechers2021fraudulent}.

Quantum memory can soften this effect. Quantum states need not be perfectly distinguishable, so predictive states with increasingly similar futures can be represented by increasingly overlapping memory states \cite{gu2012quantum,tan2014towards,garner2017provably,ho2020robust,elliott2018superior,elliott2019memory,elliott2020extreme,elliott2022quantum}. In the familiar Perturbed Coin process, the classical cost stays at one bit until two states merge, whereas its quantum counterpart decreases smoothly to zero \cite{gu2012quantum,suen2017the}. Related memory savings have been demonstrated experimentally \cite{palsson2017experimentally,ghafari2019dimensional,ghafari2019interfering, wu2023implementing}, and motivate methods for inferring and compressing quantum models \cite{ho2020robust,yang2025dimension,sundar2026quantum}. This raises the question: \emph{Must quantum memory always decrease smoothly when predictive states merge?}

We show that it need not. Two predictive states may become equivalent for quite different reasons. A common next output may send two predictive states to the same successor, after which their initial distinction no longer matters. Alternatively, two trajectories may remain distinct under every common sequence of outputs, even when a long record is needed to tell them apart. In the first case quantum memories can indeed gradually merge. In the second, they may have to remain distinguishable. We call these two modes \emph{information collapse} and \emph{synchronisation collapse}.

This is closely related to synchronisation and crypticity in computational mechanics \cite{travers2011exact,travers2011asymptotic,crutchfield2009time,mahoney2016occam,riechers2016minimized}. Synchronising to a predictive state from observations of the past is one task. Asking whether the future reveals which state the model occupied is another. Some of the information stored in a predictive state never presents itself in future statistics. A distinction that is barely visible at any fixed observation length can nevertheless become perfectly identifiable from a sufficiently long future. This is the scenario we examine.

In Sec.~II we introduce the models and memory measures, before contrasting the two collapse modes with simple illustrative examples in Sec.~III. Section~IV explains why information recoverable from the complete future constrains every exact quantum model, not just those built from classical predictive states. Section~V extends the examples to unbounded discontinuities and large mergers that remain quantumly smooth. We conclude in Sec.~VI.

\section{Stochastic processes, models, and memory}
Consider a discrete-time stationary stochastic process $\{X_t\}_{t\in\mathbb Z}$ over a finite alphabet $\X$. We denote a contiguous sequence $x_t x_{t+1}\cdots x_{t+L-1}$ of length $L$ by $x_{t:t+L}$, and concatenate consecutive words as $x_{0:L}x_{L:L+M}=x_{0:L+M}$. Its semi-infinite past and future are $\overleftarrow X=\ldots X_{-2}X_{-1}$ and $\overrightarrow X=X_0X_1\ldots$.

A generator of a stochastic process must keep information in memory between timesteps. At each step it emits $x\in\X$ and updates the memory for the next step. A classical hidden Markov model (HMM) has symbol-labelled transitions
\begin{equation}
 T^x_{kj}=P(x,k\mid j),\qquad \sum_{x,k}T^x_{kj}=1,
 \label{eq:hmm}
\end{equation}
where $j$ is the current hidden state and $k$ the next. Summing over unobserved paths through the hidden states gives the output probabilities. Such models have widespread applications, notably for speech recognition, biological sequences, and regime-switching time series \cite{rabiner1989a,eddy1996hidden,eddy1998profile,hamilton1989a}. Their parameters can be inferred from observed records using established statistical methods \cite{baum1970a,hsu2012a}. Generators are not unique; different hidden models may generate the same output statistics, and need not use the same amount of memory \cite{ruebeck2018prediction,zonnios2025quantum,riechers2025identifiability}.

For prediction, the relevant memory can be specified directly from the process statistics. Two pasts are predictively equivalent when they imply the same conditional probability $P(w\mid\overleftarrow x)$ for every future word $w$. Their equivalence classes are the predictive (or `causal') states $s_j=\varepsilon(\overleftarrow x)$, which form the memory states of a HMM referred to as the $\varepsilon$-machine of the process~\cite{crutchfield1989inferring}. This HMM is unifilar, meaning that knowing $s_j$ and the next output $x$ determines the next state $s_{\lambda(j,x)}$. With stationary weights $\pi_j$, its stored classical information is
\begin{equation}
 C_\mu=-\sum_j\pi_j\log_2\pi_j.
 \label{eq:cmu}
\end{equation}
The $\varepsilon$-machine stores the minimum information needed to predict the process from its past~\cite{shalizi2001computational}. A generator need not track the predictive state explicitly, however, and a nonunifilar classical HMM may have a smaller stationary memory entropy. We denote the minimum over all (exact) classical generators by $C_g$ \cite{ruebeck2018prediction}.

A quantum HMM (QHMM) retains a quantum state instead of a classical hidden-state label. On emitting $x$, it applies a completely positive map $\mathcal E_x$, with $\sum_x\mathcal E_x$ trace preserving. The steady state of its memory satisfies $\rhopi=\sum_x\mathcal E_x(\rhopi)$, and
\begin{equation}
 P(x_{0:L})=\Tr\!\left[\mathcal E_{x_{L-1}}\circ\cdots\circ\mathcal E_{x_0}(\rhopi)\right].
 \label{eq:word}
\end{equation}
We quantify its stationary memory by $S(\rhopi)=-\Tr(\rhopi\log_2\rhopi)$. We use $C_q$ to denote the minimum cost among pure-state unifilar quantum models, with one memory state per classical causal state. More generally, the quantum generative complexity $C_{qg}$ is the infimum over all finite-dimensional stationary QHMMs reproducing every output-word probability exactly, including mixed memory state and nonunifilar models. The resulting bounds are
\begin{equation}
 E\le C_{qg}\le C_q\le C_\mu,\qquad E\le C_{qg}\le C_g\le C_\mu,
 \label{eq:sandwich}
\end{equation}
where $E=I(\overleftarrow X;\overrightarrow X)$ is the excess entropy, or mutual information between past and future. The Holevo bound gives the first inequality because the retained memory must account for correlations between past and future \cite{gu2012quantum,cover2006elements}. We remark that $C_q=C_{qg}$ for our examples in Secs.~III, V.A and V.B, giving both a lower bound for every exact QHMM and a unifilar construction that attains it. Appendix~\ref{app:generators} gives the HMM-to-QHMM map used.

\begin{figure}[t]
\centering
\includegraphics[width=.99\columnwidth]{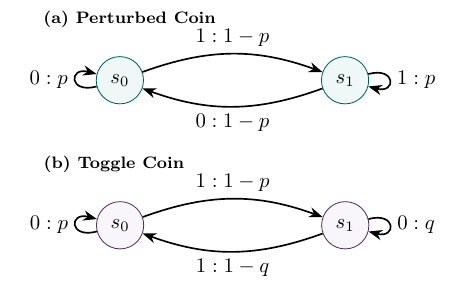}
\caption{Two binary HMMs, with transitions labelled $x:P(x\mid s)$. (a) For the symmetric Perturbed Coin, the output fixes the successor state. (b) For the Toggle Coin, the output fixes whether the state switches.}
\label{fig:hmm}
\end{figure}

\section{Two modes of collapse}
Let us begin with the symmetric Perturbed Coin of Fig.~\ref{fig:hmm}(a). Its two causal states record the most recent output. The next symbol repeats it with probability $p$, and otherwise flips it, so
\begin{equation}
 P(x\mid s_j)=\begin{cases}p,&x=j,\\1-p,&x\ne j,\end{cases}\qquad \lambda(j,x)=x.
 \label{eq:pc}
\end{equation}
At $p=1/2$ the next output no longer depends on the past. Thus $C_\mu^{\mathrm{PC}}$ falls discontinuously from one bit to zero. As the process is Markovian, all information about which state we started in is contained in the first output.

 An explicit unifilar QHMM of the process is specified by the isometry
\begin{equation}
 V\ket{\sigma_j}=\sum_{x=0}^1\sqrt{P(x\mid s_j)}\ket{\sigma_x}\ket{x},
 \qquad \braket{\sigma_0}{\sigma_1}=c,
 \label{eq:pciso}
\end{equation}
where $c=2\sqrt{p(1-p)}$. This is the provably memory-minimal unifilar QHMM of the process~\cite{suen2017the,thompson2018causal}, and indeed, the minimal QHMM in general (Appendix~\ref{app:binary}). For this model,
\begin{align}
 C_q^{\mathrm{PC}}(p)=C_{qg}^{\mathrm{PC}}(p)&=H_2\!\left(\frac{1+c}{2}\right),\notag\\
 E^{\mathrm{PC}}(p)&=1-H_2(p).
 \label{eq:pcq}
\end{align}
Here $H_2(u)=-u\log_2u-(1-u)\log_2(1-u)$ is the binary entropy. Both quantum memory quantities approach zero smoothly as $p\to1/2$, despite the jump in $C_\mu^{\mathrm{PC}}$. 
This is because the quantum memory states increasingly overlap. This overlap is possible due to the inability to retrodict the start state given the output and successor state. The output becomes increasingly less informative about the starting state as $p\to1/2$, leading to a smooth merging of the quantum states towards unit overlap. We call this \emph{information collapse}.

Now consider the Toggle Coin of Fig.~\ref{fig:hmm}(b). We again label its states $s_0$ and $s_1$, but here the labels do not record the last output. The states emit zero with probabilities $p$ and $q$, respectively. An output of 0 leaves the state unchanged, while a 1 swaps it, acting like a toggle switch. For $p\ne q$ and $0<p,q<1$, the two states give different next-symbol probabilities. As the model is finite, irreducible and unifilar, the current state can be identified from an increasingly long past~\cite{travers2011asymptotic}. At $p=q$, the output becomes an independent coin and the states merge. In contrast with the symmetric Perturbed Coin, the two emission probabilities $p$ and $q$ can be varied independently.

To distinguish the starting states, compare the probabilities they assign to the next $L$ outputs. Their classical statistical overlap, the Bhattacharyya coefficient $B_L$, is given by
\begin{equation}
 B_L(j,k)=\sum_{w\in\X^L}\sqrt{P(w\mid s_j)P(w\mid s_k)}.
 \label{eq:future}
\end{equation}
This overlap cannot increase with $L$: Observing more outputs can only help distinguish the two starting states. In the Toggle Coin, a common output never merges the states, giving
\begin{equation}
 B_L(0,1)=\Gamma^L,\qquad \Gamma=\sqrt{pq}+\sqrt{(1-p)(1-q)}.
 \label{eq:fwfidelity}
\end{equation}
For $p\ne q$ and $0<p,q<1$, we have that $\Gamma<1$ and thus $B_L\to0$ as $L\to\infty$. The complete future therefore identifies the initial state almost surely. On the other hand, for every fixed $L$, $B_L\to1$ as $p-q\to0$. Setting $p=r+\delta/2$ and $q=r-\delta/2$ gives the characteristic distinguishing length
\begin{equation}
 L_{\rm d}=\frac{1}{-\ln\Gamma}\sim\frac{8r(1-r)}{\delta^2}.
 \label{eq:ld}
\end{equation}
The asymptotic expression is for $\delta\to0$ at fixed $0<r<1$. Thus the limits $L\to\infty$ and $\delta\to0$ do not commute. The distinction survives at every nonzero $\delta$, but becomes apparent only over increasingly long records. This is \emph{synchronisation collapse}.

\begin{figure}[t]
\centering
\includegraphics[width=.99\columnwidth]{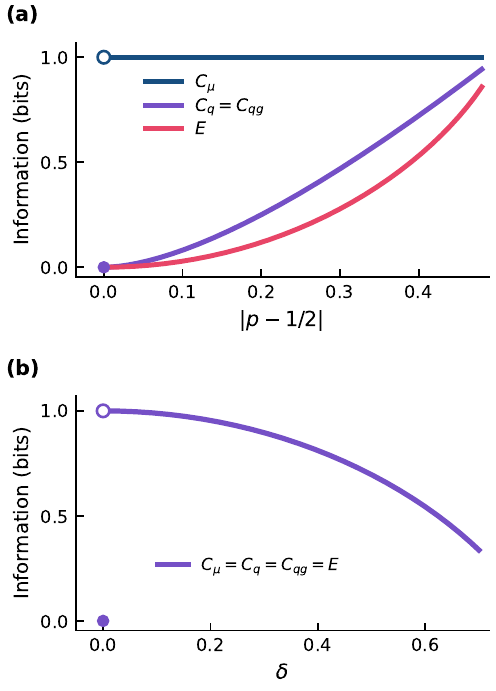}
\caption{Information stored near the mergers in (a) Perturbed Coin and (b) Toggle Coin. Classical memory $C_\mu$, quantum generative memory $C_{qg}$ and excess entropy $E$ are shown. Here the quantum generative cost is identical to $C_q$. In (a) the horizontal coordinate is $|p-1/2|$, with $p\ge1/2$. In (b), $p=r+\delta/2$ and $q=r-\delta/2$, with $r=0.6$. Hollow points indicate limits distinct from the value at collapse.}
\label{fig:comparison}
\end{figure}

The limiting overlap $B_\infty=\lim_{L\to\infty}B_L$ distinguishes the two examples. As the Perturbed Coin approaches its merger, $B_\infty\to1$. For the Toggle Coin, $B_\infty=0$ whenever $\delta\ne0$, even arbitrarily close to the merger~\footnote{We remark that other processes may have intermediate limiting overlaps $0<B_\infty<1$, and so this should not be seen as an exhaustive classification.}. Fig.~\ref{fig:comparison} shows the resulting contrast in memory costs.

\section{What future observations can reveal}
The general bounds in Eq.~\eqref{eq:sandwich} already establish that the Toggle Coin has a quantum discontinuity. For $p\ne q$ and $0<p,q<1$, the model is both unifilar and co-unifilar, and its state can be recovered from both the infinite past and the infinite future. It thus has zero crypticity, with $E^{\mathrm{TC}}=C_\mu^{\mathrm{TC}}$, precluding quantum memory savings~\cite{crutchfield2009time,mahoney2016occam,riechers2016minimized,elliott2021memory,riechers2025identifiability}. The $E$ -- $C_\mu$ sandwich therefore forces $C_q^{\mathrm{TC}}=C_{qg}^{\mathrm{TC}}=C_g^{\mathrm{TC}}=C_\mu^{\mathrm{TC}}$. At the merger, each quantity vanishes. The stationary weights are $\pi_0=(1-q)/(2-p-q)$ and $\pi_1=(1-p)/(2-p-q)$, hence
\begin{align}
 C_q^{\mathrm{TC}}=C_{qg}^{\mathrm{TC}}&=C_g^{\mathrm{TC}}=C_\mu^{\mathrm{TC}}=E^{\mathrm{TC}}\notag\\
 &=H_2\!\left(\frac{1-q}{2-p-q}\right),\qquad p\ne q.
 \label{eq:fwq}
\end{align}
It tends to one bit as $q\to p$ through unequal values, then falls discontinuously to zero. The special case $p=q$ is a memoryless source. Appendix~\ref{app:binary} gives the corresponding state-resolved argument.

The same reasoning can be applied beyond this particular model. Suppose an exact stationary QHMM is conditioned on pasts belonging to two different causal states $s_j$ and $s_k$, yielding conditional memory states $\rho_j$ and $\rho_k$ (Appendix~\ref{app:generators}). Running the model for $L$ steps and observing its output is a quantum channel. The fidelity $\mathcal F(\rho_j,\rho_k)=\|\sqrt{\rho_j}\sqrt{\rho_k}\|_1$ cannot decrease under that channel. Consequently,
\begin{equation}
 \mathcal F(\rho_j,\rho_k)\le\lim_{L\to\infty}B_L(j,k),
 \label{eq:noforget}
\end{equation}
where $B_L$ is nonincreasing with $L$. If the two complete futures are perfectly distinguishable, the conditioned memory states must have orthogonal supports. 

More generally, let $Z$ be any finite-valued property of the infinite past that can also be inferred from increasingly long futures with error tending to zero. In every stationary exact QHMM, the memory states $\rho_z$ conditioned on the different values of $Z$ must have mutually orthogonal supports. Their future output distributions become perfectly distinguishable, and fidelity cannot decrease under the channel that generates those outputs. Consequently,
\begin{equation}
 \rhopi=\bigoplus_z\pi_z\rho_z,\qquad
 S(\rhopi)=H(Z)+\sum_z\pi_z S(\rho_z).
 \label{eq:orthogonal}
\end{equation}
The direct sum separates subspaces of memory states conditioned on the different values of $Z$. The requirement to reproduce the future statistics imposes a structure where the generator must effectively carry a classical label for $Z$. Consequently $S(\rhopi)\ge H(Z)$, regardless of the internal representation.

The quantum pairwise-merger machine (QPMM) follows pairs of states that emit the same word and subsequently merge~\cite{mahoney2016occam,riechers2016minimized}. Its overlap calculation therefore also requires agreement of the terminal causal state. By contrast, $B_L$ in Eq.~\eqref{eq:future} compares output words alone. In the Toggle Coin the QPMM gives zero overlap, since its two paths never merge, although the output overlap $B_L=\Gamma^L$ decays only over increasingly long records. The distinction matters when comparing quantum memory constructions with bounds that hold for all exact generators.

\section{Larger collapses}
\subsection{A jump with quantum advantage}
\begin{figure}[t]
\centering
\includegraphics[width=.99\columnwidth]{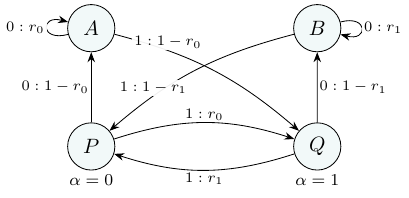}
\caption{The parity extension of the Perturbed Coin. The states are $A=(0,0)$, $P=(1,0)$, $B=(0,1)$ and $Q=(1,1)$, with the second entry the parity $\alpha$. Edges are labelled by the emitted symbol and its probability, with repeat bias $r_\alpha$. The parity difference of two trajectories is unchanged by a common output word.}
\label{fig:parity}
\end{figure}

The Toggle Coin exhibits synchronisation collapse, without any quantum memory saving over the minimal classical generator. We now show that such jumps can also occur when quantum models require less memory than the classical causal predictor. Consider adding a hidden parity bit to the Perturbed Coin: Define states $(y,\alpha)$, where $y\in\{0,1\}$ is the last output and $\alpha\in\mathbb Z_2$ is the parity label. The state repeats $y$ with probability $p+(-1)^\alpha\epsilon$, and after emitting $x$ it updates according to
\begin{equation}
 y'=x,\qquad \alpha'=\alpha+x\pmod2.
 \label{eq:parity}
\end{equation}
Take $1/2<p<1$ and $0<\epsilon<\min\{1-p,p-1/2\}$. Fig.~\ref{fig:parity} shows the four-state model. All four states have stationary probability $1/4$, since the unlabelled transition matrix is doubly stochastic. For $\epsilon>0$, the different parities are distinguishable from sufficiently long output words. They are also determined by the infinite past (see $k=2$ case of the cyclic argument in Appendix~\ref{app:cyclic}). Thus the parities require orthogonal quantum memory sectors, but the two states within each parity sector may still overlap.

Writing $r_\alpha=p+(-1)^\alpha\epsilon$ and $c_\alpha=2\sqrt{r_\alpha(1-r_\alpha)}$, the orthogonal-sector fidelity bound applies to every exact QHMM. A unifilar construction attains it within each sector (Appendix~\ref{app:binary}), giving
\begin{equation}
 C_q=C_{qg}=1+\frac12\sum_{\alpha=0}^1H_2\!\left(\frac{1+c_\alpha}{2}\right),\quad \epsilon>0.
 \label{eq:paritycost}
\end{equation}
At $\epsilon=0$ the parity loses its predictive meaning and the model reduces to the Perturbed Coin. It follows that
\begin{equation}
 \lim_{\epsilon\downarrow0}C_{qg}(\epsilon)-C_{qg}(0)=1\ \mathrm{bit}.
 \label{eq:onebit}
\end{equation}
Meanwhile $C_\mu=2$ bits away from collapse and $C_\mu=1$ bit at it. Thus $C_q<C_\mu$ on both sides for $p\ne1/2$. The classical generative complexity satisfies $C_{qg}\le C_g\le C_\mu$, but these bounds do not determine its value.

\subsection{Unbounded jumps}
Now consider replacing parity by a cyclic index $\alpha\in\mathbb Z_k$. Choose a binary pattern $\tau_\alpha\in\{\pm1\}$ whose least cyclic period is $k$ (e.g., one entry of $-1$ and all others $+1$), and consider
\begin{align}
 P(x=y\mid y,\alpha)&=r_\alpha=p+\epsilon\tau_\alpha,\notag\\
 y'&=x,\qquad \alpha'=\alpha+x\pmod k.
 \label{eq:cyclic}
\end{align}
Whenever $0<r_\alpha<1$, all $2k$ states have equal stationary weight. We additionally take $0<\epsilon<\min\{1-p,p-1/2\}$, independently of $k$, so that every bias lies between $1/2$ and $1$. Two trajectories with different cycle indices never merge under a common word, and a pattern of least period $k$ makes the index recoverable from both the infinite past and future following the same argument as for the parity case. Finite-state synchronisation \cite{travers2011asymptotic} ensures past recovery, which we also prove directly in Appendix~\ref{app:cyclic}. By Eq.~\eqref{eq:sandwich}, $E\ge\log_2k$ implies $C_{qg}\ge\log_2k$.

Yet a short record need reveal almost nothing about the cycle. Writing $D_{\mathrm{tr}}(P,Q)=\tfrac12\sum_w|P(w)-Q(w)|$ for the trace distance between classical output distributions, the next-symbol probabilities in the cyclic model are a mixture of the biases $r_\alpha$, whatever outputs have already been observed. The conditional probabilities therefore differ from those of the Perturbed Coin by at most $\epsilon$. Comparing the two processes from the same first output gives
\begin{equation}
 D_{\mathrm{tr}}\!\left(P_{k,\epsilon}^{(L)},P_{\rm PC}^{(L)}\right)\le (L-1)\epsilon.
 \label{eq:trace}
\end{equation}
The bound does not depend on $k$. Taking $L\to\infty$ first reveals the cyclic index for any fixed $\epsilon>0$; taking $\epsilon\to0$ first removes its signature from each fixed-length record. The two limits need not commute. We can take $k=2^m$ and any $\epsilon_m\downarrow0$ satisfying the stated constraint, keeping $p$ fixed. Then, for every fixed $L$, the word statistics converge to those of the same two-state Perturbed Coin, while
\begin{equation}
 C_{qg}(P_{2^m,\epsilon_m})\ge m\longrightarrow\infty.
 \label{eq:headline}
\end{equation}
Recovery of the cyclic index and the fidelity bound within each sector constrain every exact QHMM. A unifilar QHMM attains both bounds, giving the exact minimum quantum memory cost for every admissible $k$ and nonzero $\epsilon$ (Appendix~\ref{app:cyclic}).
\begin{align}
 C_q=C_{qg}&=\log_2k+\frac1k\sum_\alpha H_2\!\left(\frac{1+2\sqrt{r_\alpha(1-r_\alpha)}}2\right),\notag\\
 E&=\log_2k+\frac1k\sum_\alpha[1-H_2(r_\alpha)].
 \label{eq:cycliccost}
\end{align}
For fixed $k$ and $p$, the quantum cost has a downward jump of $\log_2k$ bits at $\epsilon=0$. Here $C_\mu=1+\log_2k$, with $C_q<C_\mu$ for $\epsilon>0$ and $C_{qg}\le C_g\le C_\mu$. The cyclic index contributes $\log_2k$ to past-future mutual information, although no fixed record need reveal it reliably. We can strengthen the limit by taking $p_m=1/2+2\epsilon_m$ with $0<\epsilon_m<1/6$ tending to zero. The biases remain strictly between $1/2$ and $1$, and comparison of each conditional repeat probability directly with $1/2$ gives
\begin{equation}
 D_{\mathrm{tr}}\!\left(P_{2^m,\epsilon_m}^{(L)},P_{\rm fair}^{(L)}\right)\le 3(L-1)\epsilon_m.
 \label{eq:fairlimit}
\end{equation}
Thus even the statistics of a memoryless fair coin can be approached while the exact quantum generative complexity diverges. The distinct cyclic memory sectors remain necessary even as their effect disappears from every fixed observation window. Related constructions hide structure from low-order correlations~\cite{riechers2021fraudulent}. Here the convergence concerns the full distribution of each finite-length record. At any fixed observation length, the fair coin itself provides an arbitrarily accurate memoryless approximation in this limit.

\subsection{Smooth mergers of arbitrary size}
Conversely, a large classical jump need not force a corresponding jump in quantum memory. Take an observable $N$-state Markov chain with
\begin{equation}
 P(k\mid j)=\frac1N+\epsilon\Delta_{kj}.
 \label{eq:smoothN}
\end{equation}
Choose $\Delta$ with zero column sums, to preserve normalisation, and zero row sums, to make the stationary distribution uniform. Assume its columns are distinct and take $\epsilon>0$ sufficiently small that every transition probability is positive. The $N$ causal states are then distinct, so $C_\mu=\log_2N$. At $\epsilon=0$ the outputs become independent and $C_\mu$ falls discontinuously to zero.

There is nevertheless a simple exact unifilar QHMM generator of the process. Encode each state as
$\ket{\sigma_j}=\sum_k\sqrt{P(k\mid j)}\ket{k}$. As $\epsilon\to0$, all the $\ket{\sigma_j}$ approach the same vector, so their stationary mixture approaches a pure state and its entropy vanishes. In particular, the sharp entropy-continuity bound~\cite{audenaert2007a} forces $C_q\to0$ (and hence $C_{qg}\to0$) for any fixed $N$ (Appendix~\ref{app:smooth}).

For example, take $\Delta_{kj}=\mathbf{1}_{k=j}-1/N$, where $\mathbf{1}_{k=j}$ is one when $k=j$ and zero otherwise. Then $C_\mu=\log_2N$ for $0<\epsilon<1$, while taking $\epsilon_N=1/N$ gives $C_q\to0$ as $N\to\infty$ (Appendix~\ref{app:smooth}). Unlike the cyclic example, these quantum states approach the same vector. Thus the jump in $C_\mu$ can grow without bound while the quantum memory entropy tends to zero~\footnote{Note however that we do not establish whether a corresponding jump occurs in the minimum classical generative cost $C_g$.}.

Continuity at a memoryless limit also follows under a more general condition. For any stationary process with $2\le n<\infty$ recurrent causal states, write $\delta=1-2^{-E}$. Its quantum memory costs obey
\begin{equation}
 E\le C_{qg}\le C_q\le H_2(\delta)+\delta\log_2(n-1).
 \label{eq:boundedcollapse}
\end{equation}
Thus, along any family with a uniformly bounded number of causal states, $C_{qg}\to0$ exactly when $E\to0$. The proof constructs a quantum generator whose stationary memory becomes nearly pure as the past-future information vanishes (Appendix~\ref{app:bounded}).

\section{Discussion}
The Perturbed Coin process straightforwardly illustrates quantum memory advantage: A classical model assigns fully distinct memory states to two predictive states, whereas a quantum model can store them as overlapping states without introducing error in the target statistics that can be generated from them. Their overlap grows as the process approaches a memoryless limit, and the quantum cost decreases smoothly \cite{gu2012quantum,suen2017the,ho2020robust,ghafari2025error}. It is tempting to extrapolate that smooth behaviour as a general property of quantum statistical complexity. Yet, another simple process, the Toggle Coin, shows that it is not.

The distinction arises due to the dynamics of different predictive states evolving under the same output sequence. For the Perturbed Coin, the trajectories meet after one output, transitioning into the same successor state, irrespective of the initial state. Their starting distinction is exhausted and cannot appear in later outputs. For the Toggle Coin, however, the trajectories always remain apart, and the statistical differences between their output distributions accumulate with record length, so the start state can be identified with arbitrarily small error. An exact quantum memory must preserve their distinction for that reason, even though the length of data needed to make this identification grows as $p\to q$. Subsequent evolution and measurement cannot turn two overlapping states into perfectly distinguishable output records.


Excess entropy gives a particularly simple account of the examples with synchronisation collapse. A predictive state label that can be determined by each of the past and future output strings contributes its full Shannon entropy to their mutual information, irrespective of how long an observer must wait to identify it. For the parity and cyclic examples this lower bound is enough to establish a jump, but not its exact size. Future overlap supplies the stronger statement by fixing the optimal quantum cost. For other processes, information held within the causal state can be irretrievable from the future, referred to as a model's crypticity \cite{crutchfield2009time,mahoney2011how}. Such crypticity represents an ineradicable redundancy for causal predictors, and some redundancy can persist even in memory-minimal quantum generators, as in the Perturbed Coin (Eq.~\eqref{eq:pcq}). Nevertheless, Eq.~\eqref{eq:boundedcollapse} shows that excess entropy controls the quantum cost from above whenever the number of causal states is uniformly bounded. For the cyclic construction, the finite-word statistics converge, but the excess entropy remains at least $\log_2k$ and therefore does not tend to zero.

These examples distinguish two ways in which predictive states can merge, with the distinction leading to sharp differences in the behaviour of quantum memory costs. They show that agreement on every fixed observation scale does not control the memory required for exact quantum generation; rather, the decisive distinction is whether information about the starting state is lost, or persists in a form that takes longer to observe.

\acknowledgments
This work was funded by the University of Manchester Dame Kathleen Ollerenshaw Fellowship. 

{\bf{Generative AI use.}} In preparation of this work, the authors used various OpenAI and Anthropic models to refine the research question, assist in developing and verifying mathematical results and proofs, generate conceptual illustrations, create data plotting scripts, and assist with drafting and editing the manuscript. All mathematical derivations, data plots, and scientific claims were independently verified by the authors, who take full responsibility for the content of the manuscript.

\appendix
\section{Classical and quantum generators}
\label{app:generators}
A classical HMM with $T^x_{kj}=P(x,k\mid j)$ can be exactly recast as an exact QHMM, with the same memory cost, using orthogonal memory basis states $\{\ket j\}$ and Kraus operators
\begin{equation}
 K_{xkj}=\sqrt{T^x_{kj}}\ket k\!\bra j,\qquad
 \mathcal E_x(\rho)=\sum_{k,j}K_{xkj}\rho K_{xkj}^\dagger.
 \label{eq:clqmap}
\end{equation}
The normalisation of $T^x_{kj}$ gives $\sum_{x,k,j}K_{xkj}^\dagger K_{xkj}=I$. 

Generally, there exist more memory-economical QHMM constructions~\cite{elliott2021memory}. Define an isometry $V$ and states $\{\ket{\sigma_j}\}$ in one-to-one correspondence with the states of the HMM, such that 
\begin{equation}
V\ket{\sigma_j}=\sum_{k,x}\sqrt{T^x_{kj}}\ket{\sigma_k}\ket{x}\ket{k}.
\end{equation}
This defines a valid isometry for any valid HMM, with $\{\ket{\sigma_j}\}$ forming the QHMM memory states. The final register $\ket{k}$ is an orthogonal flag for the successor state that is traced out after each step, not retained in the memory. It follows that these memory states have a Gram matrix satisfying
\begin{equation}
 \braket{\sigma_j}{\sigma_{j'}}=\sum_{k,x}\sqrt{P(x,k\mid j)P(x,k\mid j')}.
 \label{eq:appgram}
\end{equation}
Since these are generally non-orthogonal, the entropy of the stationary QHMM memory $\rho_\pi=\sum_j \pi_j \ket{\sigma_j}\bra{\sigma_j}$ is typically smaller than (and never exceeds) the Shannon entropy $H(\pi)$ of the original HMM. The isometry can be used to define a corresponding set of quantum instruments that realise the per-output-symbol evolution of the memory system. Denoting these channels by $\mathcal{E}_x$, and their concatenation $\mathcal{E}_{w=x_{0:L}}=\mathcal{E}_{x_{L-1}}\circ\ldots\circ\mathcal{E}_{x_0}$, we have that $P(w\mid j)=\Tr[\mathcal E_w(\rho_j)]$, with $\rho_j=\ket{\sigma_j}\!\bra{\sigma_j}$, for every finite-length word.

For the lower bound, we must also consider an arbitrary stationary QHMM, not only the construction above. Given an observed past word $u=x_{-m:0}$ with $P(u)>0$, let $\rho_u=\mathcal E_u(\rho_\pi)/P(u)$ be its conditioned memory. Stationarity gives
\begin{equation}
 \rho_u=\sum_{x\in\X}\frac{P(xu)}{P(u)}\rho_{xu}.
 \label{eq:appconditional}
\end{equation}
The matrix entries of the conditioned memories form bounded martingales as the observed past is extended, and hence converge almost surely \cite{kallenberg2021foundations}. Their limits reproduce the conditional probability of every finite future word, since $P(w\mid u)=\Tr[\mathcal E_w(\rho_u)]$. Averaging the limiting memories over pasts with a given causal state $s_j$, or with another past-measurable label $Z=z$, yields states $\rho_j$ or $\rho_z$ reproducing the corresponding conditional futures, with $\rho_\pi=\sum_j\pi_j\rho_j$ or $\rho_\pi=\sum_zP(z)\rho_z$.

Applying the length-$L$ output channel to two such conditional states yields $\mathcal F(\rho_j,\rho_k)\le B_L(j,k)$ by fidelity monotonicity. If the complete future identifies the two labels with vanishing error, $B_L\to0$ and their memory supports are orthogonal. For several labels this gives the direct sum and entropy identity in Eq.~\eqref{eq:orthogonal}. No unifilarity assumption is made; the argument applies equally to mixed and nonunifilar QHMMs.

\section{Two-state and parity minima}
\label{app:binary}
For the symmetric Perturbed Coin process, output $x$ sends both initial states to state $x$. Their infinite-future output overlap is therefore $c=2\sqrt{p(1-p)}$. The isometry in Eq.~\eqref{eq:pciso} achieves this overlap. For the two-state Perturbed Coin, the familiar overlap bound gives the minimal entropy within the class of pure unifilar quantum models. This is consistent with the causal state correspondence and fidelity arguments of Refs.~\cite{suen2017the, thompson2018causal}. Neither explicitly establishes the entropy minimum over arbitrary stationary nonunifilar instruments, as required by $C_{qg}$. We establish the entropy minimum directly, without assuming causal state correspondence.

Let $\omega=\beta\rho+(1-\beta)\sigma$ be a mixture of two arbitrary density operators, and $f=\mathcal F(\rho,\sigma)$. For any normalised $\ket\phi$, write $a=\arccos\sqrt{\langle\phi|\rho|\phi\rangle}$ and $b=\arccos\sqrt{\langle\phi|\sigma|\phi\rangle}$. The Bures-angle triangle inequality gives $a+b\ge\theta=\arccos f$. To bound $\langle\phi|\omega|\phi\rangle=\beta\cos^2a+(1-\beta)\cos^2b$, it suffices to maximise over $a+b=\theta$, since both terms decrease with their respective angles in $[0,\pi/2]$. Setting $b=\theta-a$ and expanding the double angles gives the objective
\begin{align}
 \langle\phi|\omega|\phi\rangle=\tfrac12&+\tfrac12[\beta+(1-\beta)\cos(2\theta)]\cos(2a)\nonumber\\
 &+\tfrac12(1-\beta)\sin(2\theta)\sin(2a).
\end{align}
The sum of the sine and cosine terms is bounded by its amplitude, giving
\begin{equation}
\langle\phi|\omega|\phi\rangle\leq\frac{1+\sqrt{1-4\beta(1-\beta)(1-f^2)}}2=:u.
 \label{eq:appu}
\end{equation}
Thus $\lambda_{\max}(\omega)\le u$. Since $u\ge1/2$, the ordered spectrum $(u,1-u,0,\ldots)$ has a first entry no smaller than the largest eigenvalue of $\omega$, and its first two entries already sum to one. It therefore majorises the spectrum of $\omega$, and Schur concavity of entropy gives
\begin{equation}
 S(\omega)\ge H_2(u),
 \label{eq:appbinary}
\end{equation}
with equality for two pure states of overlap $f$, whose mixture has eigenvalues $u$ and $1-u$ (and zeros in any remaining dimensions). This bound is independent of dimension. For a two-causal-state process, take $\rho$ and $\sigma$ to be the memories conditioned on the two causal states (Appendix~\ref{app:generators}), so that $\omega=\rho_\pi$. Since $u$ increases with $f$ and $H_2(u)$ decreases for $u\ge1/2$, we can substitute $B_\infty$ for $f$ to obtain a lower bound valid for any exact stationary QHMM. The Perturbed Coin construction attains this bound. For the Toggle Coin, $B_\infty=0$ and the classical two-state model already attains the resulting orthogonality bound.

For the parity extension, the transition matrix on $(y,\alpha)$ is doubly stochastic, so each of the four states has stationary probability $1/4$. For pairs with opposite parity, the overlap of common output words evolves under a nonnegative matrix with row sum
$\Gamma_\epsilon=\sqrt{p^2-\epsilon^2}+\sqrt{(1-p)^2-\epsilon^2}<1$ for $\epsilon\ne0$. The other opposite-parity pairs reach this pair class after one common output. This is also the $k=2$, $\tau=(+1,-1)$ case of Appendix~\ref{app:cyclic}; its parity is therefore also determined by the complete past. The two parities therefore give distinguishable complete futures, forcing orthogonal memory sectors in every exact QHMM. Within a fixed sector $\alpha$, the last-output pair merges after one symbol and has maximal overlap $c_\alpha=2\sqrt{r_\alpha(1-r_\alpha)}$. Eq.~\eqref{eq:appbinary} bounds each sector below by $H_2[(1+c_\alpha)/2]$. Taking a direct sum of the corresponding pure state isometries attains both bounds simultaneously. This proves Eq.~\eqref{eq:paritycost}. In particular, $C_q=C_{qg}$ even though the minimisation defining $C_{qg}$ includes all stationary QHMMs.

\section{Cyclic models}
\label{app:cyclic}
In Eq.~\eqref{eq:cyclic}, the stationary distribution over
$(y,\alpha)\in\{0,1\}\times\mathbb Z_k$ is uniform. Each state has
two incoming transitions whose probabilities sum to one. We assume
$0<r_\alpha<1$ for every $\alpha$. We first show that the cyclic index of the start state
can be identified from the complete future. Two candidate states with
indices $\alpha$ and $\alpha+d$, $d\ne0$, retain this difference
after every common output $x$, since both indices advance by $x$.
For a pair with the same last output $y$, the overlap of their
one-step output distributions is
\begin{equation}
 h_{\alpha,d}=\sqrt{r_\alpha r_{\alpha+d}}+
 \sqrt{(1-r_\alpha)(1-r_{\alpha+d})}\le1,
 \label{eq:forwardpair}
\end{equation}
with strict inequality whenever the two biases differ. After the
first common output, the last-output $y$ labels coincide. Since $\tau$ has least cyclic period $k$, every nonzero shift $d$ gives $r_\beta\ne r_{\beta+d}$ for some $\beta$. Repeated common outputs of $1$ advance both indices around the cycle without changing their difference, so every distinct-index pair can reach a position where its one-step output overlap is strictly less than one. All transitions along this
path have positive probability. The matrix that propagates the
output-overlap weights of such pairs is therefore finite and
substochastic, with some fixed power having every row sum strictly
below one. Its spectral radius is less than one, and the overlap of
the length-$L$ future-word distributions tends to zero.

Past recoverability follows from asymptotic synchronisation of the finite unifilar presentation \cite{travers2011asymptotic}. We also give a direct proof. The forward HMM
is \emph{not} co-unifilar. Knowing the successor and emitted symbol does not
fix the preceding last-output label. Instead, we use the stationary
time-reversed process. Write $y_t=X_{t-1}$, so the complete past
already specifies $y_0=X_{-1}$. Under the uniform stationary measure,
Bayes' rule gives the reverse-time transition
\begin{equation}
 (y,\alpha)\xrightarrow{z}(z,\alpha-y),\qquad
 Q(z\mid y,\alpha)=
 \begin{cases}
 r_{\alpha-y},&z=y,\\
 1-r_{\alpha-y},&z\ne y,
 \end{cases}
 \label{eq:reversecyclic}
\end{equation}
where all cyclic indices are taken modulo $k$ and
$z=X_{t-2}$ is the preceding output. This is a unifilar presentation
of the reversed output process, not a co-unifilar presentation of
the forward HMM. Crucially, we need only compare different indices
$\alpha$ and $\alpha+d$ with the \emph{same known} $y$.
Conditioned on a common reversed output word, their index
difference remains $d$. The reverse pair-weight matrix $M_d$,
indexed by $(y,\alpha)$, has nonzero entries
\begin{equation}
 (M_d)_{(y,\alpha),(z,\alpha-y)}
 =\sqrt{Q(z\mid y,\alpha)Q(z\mid y,\alpha+d)}.
 \label{eq:reversepair}
\end{equation}
Its row sum is $h_{\alpha-y,d}$ from Eq.~\eqref{eq:forwardpair}.
For each $d\ne0$, least cyclic period $k$ ensures some $\beta$ for
which $r_\beta\ne r_{\beta+d}$. From any $(y,\alpha)$, a string of
reverse-time ones brings $\alpha-y$ through every residue modulo $k$.
Since every reverse pair can reach a row with sum strictly below one
along a path of positive weight, finiteness ensures that some power of
$M_d$ has every row sum strictly below one. Hence $\rho(M_d)<1$. The overlap of length-$L$ past-word
distributions for two different indices, conditional on the known
$y_0=y$, tends to zero.

There are only finitely many possible hidden states. Vanishing
pairwise output overlaps imply that the optimal identification error
from length-$L$ observed records tends to zero. Consequently
the initial cyclic index is almost surely recoverable from the infinite future and, conditional
on the already observed $y_0$, from the infinite past. This proves
$E\ge H(\alpha)=\log_2k$ and gives mutually orthogonal quantum
memory sectors labelled by the cyclic index.

Within a sector $\alpha$, the pair of last-output-labelled states merge after one symbol, with maximal overlap $c_\alpha=2\sqrt{r_\alpha(1-r_\alpha)}$. The memory lower bound of Appendix~\ref{app:binary} applies within each sector. A direct sum of the sector isometries,
\begin{equation}
 V\ket{\sigma_{y,\alpha}}=
 \sum_{x=0}^1\sqrt{P(x\mid y,\alpha)}\ket{\sigma_{x,\alpha+x}}\ket x,
 \label{eq:appcycliciso}
\end{equation}
attains the bound, proving $C_q=C_{qg}$ in Eq.~\eqref{eq:cycliccost}.

To evaluate the excess entropy, note that the variable $\alpha$, shared between past and future, contributes $H(\alpha)=\log_2k$. Conditioned on $\alpha$, all dependence of the future on the last output $Y=X_{-1}$ passes through the next symbol $X_0$. Because the stationary distribution over $(Y,\alpha)$ is uniform, $Y$ is fair even conditional on $\alpha$, and $I(Y;X_0\mid\alpha)=k^{-1}\sum_\alpha[1-H_2(r_\alpha)]$, proving the second expression in Eq.~\eqref{eq:cycliccost}.

For the trace distance bound, couple the cyclic model to the symmetric Perturbed Coin, choosing the same uniformly distributed first symbol. Conditioned on matching outputs so far, the next-symbol probabilities differ by at most $\epsilon$, so a first mismatch in $L$ outputs has probability at most $(L-1)\epsilon$. To obtain Eq.~\eqref{eq:fairlimit}, instead compare each conditional repeat probability $r_\alpha$ with $1/2$; their difference is at most $|p_m-1/2|+\epsilon_m=3\epsilon_m$, and the initial output is fair in both processes. The coupling inequality gives the trace distance bounds quoted in the Main Text.

\section{Bounding quantum memory costs with excess entropy}
\label{app:bounded}
Let $s_j$, $1\le j\le n$, be recurrent causal states with stationary weights $\pi_j>0$, and let $P_j^{(L)}(w)$ be the conditional distribution of the next $L$ outputs. Take $P^{(L)}=\sum_j\pi_jP_j^{(L)}$ and define the unit vectors
\begin{align}
 \ket{\eta_j^{(L)}}&=\sum_{w\in\X^L}\sqrt{P_j^{(L)}(w)}\ket w,\notag\\
 \ket{\phi_L}&=\sum_w\sqrt{P^{(L)}(w)}\ket w.
 \label{eq:appfuturevectors}
\end{align}
For $D_j^{(L)}=D(P_j^{(L)}\Vert P^{(L)})$, monotonicity of R\'enyi divergence gives $|\langle\phi_L|\eta_j^{(L)}\rangle|^2\ge2^{-D_j^{(L)}}$ \cite{vanerven2014renyi}. Let $\rho_L=\sum_j\pi_j\ket{\eta_j^{(L)}}\!\bra{\eta_j^{(L)}}$. Its largest eigenvalue then satisfies
\begin{align}
 \lambda_{\max}(\rho_L)
 &\ge \langle\phi_L|\rho_L|\phi_L\rangle
 \ge\sum_j\pi_j2^{-D_j^{(L)}}\notag\\
 &\ge2^{-I(S_0;X_{0:L})}\ge2^{-E},
 \label{eq:appboundedlargest}
\end{align}
where the third inequality is Jensen's, and the last uses the predictive sufficiency of the causal state variable $S_0$.

The nonzero eigenvalues of $\rho_L$ agree with those of the $n\times n$ matrix with entries $\sqrt{\pi_j\pi_k}B_L(j,k)$, where $B_L$ is the finite-future overlap of Eq.~\eqref{eq:future}. As $L\to\infty$ these matrices converge to the weighted Gram matrix with entries $\sqrt{\pi_j\pi_k}B_\infty(j,k)$. This is the stationary memory spectrum of a valid pure-state unifilar QHMM. Indeed, the limiting Gram matrix is positive semidefinite and satisfies the overlap recursion induced by the first output. Choosing memory vectors with those inner products therefore defines an isometry via $\ket{\sigma_j}\mapsto\sum_x\sqrt{P(x\mid s_j)}\ket{\sigma_{\lambda(j,x)}}\ket x$. The resulting generator reproduces every finite output-word probability and has memory rank at most $n$ \cite{binder2018practical,liu2019optimal,elliott2021memory,sundar2026quantum}.

We use this construction only to upper-bound the minimal memory entropy. For this QHMM, Eq.~\eqref{eq:appboundedlargest} gives $1-\lambda_{\max}(\rho_\pi)\le\delta=1-2^{-E}$. Since $E\le H(S_0)\le\log_2n$, we also have $\delta\le1-1/n$. At fixed largest eigenvalue, entropy is maximised when the other $n-1$ eigenvalues are equal. The resulting expression is decreasing for $\lambda_{\max}(\rho_\pi)\ge1/n$, giving
\begin{align}
 C_{qg}\le C_q&\le S(\rho_\pi)\notag\\
 &\le H_2\!\left(1-\lambda_{\max}(\rho_\pi)\right)\notag\\
 &\quad +(1-\lambda_{\max}(\rho_\pi))\log_2(n-1)\notag\\
 &\le H_2(\delta)+\delta\log_2(n-1).
 \label{eq:appboundedentropy}
\end{align}
Together with the general Holevo lower bound $E\le C_{qg}$, this proves Eq.~\eqref{eq:boundedcollapse}. For one causal state the process is memoryless.

\section{Smooth Markovian mergers}
\label{app:smooth}
For Eq.~\eqref{eq:smoothN}, choose pure states $\ket{\sigma_j}=\sum_k\sqrt{P(k\mid j)}\ket k$. Their Gram matrix obeys Eq.~\eqref{eq:appgram}, so they define a valid unifilar QHMM. Since the rows and columns of $\Delta$ sum to zero, the stationary distribution is uniform, and the steady-state memory is $\rho_\epsilon=N^{-1}\sum_j\ket{\sigma_j}\!\bra{\sigma_j}$. As $\epsilon\to0$, every state approaches the same vector, and $\rho_0$ is pure. Let $t_\epsilon=\tfrac12\|\rho_\epsilon-\rho_0\|_1$. The sharp entropy-continuity bound~\cite{audenaert2007a} gives
\begin{equation}
 0\le C_{qg}\le C_q\le S(\rho_\epsilon)
 \le H_2(t_\epsilon)+t_\epsilon\log_2(N-1)\longrightarrow0,
 \label{eq:appFA}
\end{equation}
for $t_\epsilon\le1-1/N$. For each $N$, distinct columns of $\Delta$ give distinct conditional future distributions and $C_\mu=\log_2N$ for $\epsilon>0$, while at zero the output is memoryless. For the particular choice $\Delta_{kj}=\mathbf{1}_{k=j}-1/N$, let $a=(1-\epsilon)/N$. The overlap between any two distinct memory states is $g=2\sqrt{a(a+\epsilon)}+(N-2)a$. The weighted Gram matrix has diagonal entries $1/N$ and off-diagonal entries $g/N$, and so the stationary memory has eigenvalues $1-s$ and $s/(N-1)$ (the latter with multiplicity $N-1$), where
\begin{equation}
 s=\frac{N-1}{N}(\sqrt{a+\epsilon}-\sqrt a)^2\le\epsilon.
\end{equation}
The entropy of this construction is $S(\rho_\epsilon)=H_2(s)+s\log_2(N-1)$, an upper bound on $C_q$. Taking $\epsilon_N=1/N$ thus gives $C_q\to0$ as $N\to\infty$, even as $C_\mu$ grows without bound.

\bibliographystyle{apsrev4-2}
\bibliography{references}

@article{crutchfield1989inferring,
  author  = {J. P. Crutchfield and K. Young},
  title   = {Inferring statistical complexity},
  journal = {Physical Review Letters},
  volume  = {63},
  pages   = {105--108},
  year    = {1989},
  doi     = {10.1103/PhysRevLett.63.105}
}

@article{shalizi2001computational,
  author  = {C. R. Shalizi and J. P. Crutchfield},
  title   = {Computational mechanics: Pattern and prediction, structure and simplicity},
  journal = {Journal of Statistical Physics},
  volume  = {104},
  pages   = {817--879},
  year    = {2001},
  doi     = {10.1023/A:1010388907793}
}

@article{ruebeck2018prediction,
  author  = {Joshua B. Ruebeck and Ryan G. James and John R. Mahoney and James P. Crutchfield},
  title   = {Prediction and generation of binary {M}arkov processes: Can a finite-state fox catch a {M}arkov mouse?},
  journal = {Chaos},
  volume  = {28},
  number  = {1},
  pages   = {013109},
  year    = {2018},
  doi     = {10.1063/1.5003041}
}

@article{gu2012quantum,
  author  = {M. Gu and K. Wiesner and E. Rieper and V. Vedral},
  title   = {Quantum mechanics can reduce the complexity of classical models},
  journal = {Nature Communications},
  volume  = {3},
  pages   = {762},
  year    = {2012},
  doi     = {10.1038/ncomms1761}
}

@article{palsson2017experimentally,
  author  = {M. S. Palsson and M. Gu and J. Ho and H. M. Wiseman and G. J. Pryde},
  title   = {Experimentally modeling stochastic processes with less memory by the use of a quantum processor},
  journal = {Science Advances},
  volume  = {3},
  pages   = {e1601302},
  year    = {2017},
  doi     = {10.1126/sciadv.1601302}
}

@article{ghafari2025error,
  author  = {Farzad Ghafari and Mile Gu and Joseph Ho and Jayne Thompson and Whei Yeap Suen and Howard M. Wiseman and Geoff J. Pryde},
  title   = {Error-tolerant witnessing of divergences in classical and quantum statistical complexity},
  journal = {Quantum Science and Technology},
  volume  = {10},
  number  = {3},
  pages   = {035040},
  year    = {2025},
  doi     = {10.1088/2058-9565/addfff}
}

@article{mahoney2016occam,
  author  = {J. R. Mahoney and C. Aghamohammadi and J. P. Crutchfield},
  title   = {Occam's quantum strop: Synchronizing and compressing classical cryptic processes via a quantum channel},
  journal = {Scientific Reports},
  volume  = {6},
  pages   = {20495},
  year    = {2016},
  doi     = {10.1038/srep20495}
}

@article{riechers2016minimized,
  author  = {P. M. Riechers and J. R. Mahoney and C. Aghamohammadi and J. P. Crutchfield},
  title   = {Minimized state complexity of quantum-encoded cryptic processes},
  journal = {Physical Review A},
  volume  = {93},
  pages   = {052317},
  year    = {2016},
  doi     = {10.1103/PhysRevA.93.052317}
}

@article{binder2018practical,
  author  = {F. C. Binder and J. Thompson and M. Gu},
  title   = {Practical unitary simulator for non-{M}arkovian complex processes},
  journal = {Physical Review Letters},
  volume  = {120},
  pages   = {240502},
  year    = {2018},
  doi     = {10.1103/PhysRevLett.120.240502}
}

@article{suen2017the,
  author  = {W. Y. Suen and J. Thompson and A. J. P. Garner and V. Vedral and M. Gu},
  title   = {The classical--quantum divergence of complexity in modelling spin chains},
  journal = {Quantum},
  volume  = {1},
  pages   = {25},
  year    = {2017},
  doi     = {10.22331/q-2017-08-11-25}
}

@article{travers2011exact,
  author  = {N. F. Travers and J. P. Crutchfield},
  title   = {Exact synchronization for finite-state sources},
  journal = {Journal of Statistical Physics},
  volume  = {145},
  pages   = {1181--1201},
  year    = {2011},
  doi     = {10.1007/s10955-011-0342-4}
}

@article{lohr2009properties,
  author  = {Wolfgang L{\"o}hr},
  title   = {Properties of the Statistical Complexity Functional and Partially Deterministic {HMM}s},
  journal = {Entropy},
  volume  = {11},
  number  = {3},
  pages   = {385--401},
  year    = {2009},
  doi     = {10.3390/e110300385}
}

@article{tan2014towards,
  author  = {R. Tan and D. R. Terno and J. Thompson and V. Vedral and M. Gu},
  title   = {Towards quantifying complexity with quantum mechanics},
  journal = {European Physical Journal Plus},
  volume  = {129},
  pages   = {191},
  year    = {2014},
  doi     = {10.1140/epjp/i2014-14191-2}
}

@article{liu2019optimal,
  author  = {Q. Liu and T. J. Elliott and F. C. Binder and C. {Di Franco} and M. Gu},
  title   = {Optimal stochastic modeling with unitary quantum dynamics},
  journal = {Physical Review A},
  volume  = {99},
  pages   = {062110},
  year    = {2019},
  doi     = {10.1103/PhysRevA.99.062110}
}

@article{elliott2021memory,
  author  = {Thomas J. Elliott},
  title   = {Memory Compression and Thermal Efficiency of Quantum Implementations of Nondeterministic Hidden {M}arkov Models},
  journal = {Physical Review A},
  volume  = {103},
  pages   = {052615},
  year    = {2021},
  doi     = {10.1103/PhysRevA.103.052615}
}

@article{travers2011asymptotic,
  author  = {N. F. Travers and J. P. Crutchfield},
  title   = {Asymptotic synchronization for finite-state sources},
  journal = {Journal of Statistical Physics},
  volume  = {145},
  pages   = {1202--1223},
  year    = {2011},
  doi     = {10.1007/s10955-011-0349-x}
}

@book{kallenberg2021foundations,
  author    = {Olav Kallenberg},
  title     = {Foundations of Modern Probability},
  edition   = {3},
  series    = {Probability Theory and Stochastic Modelling},
  volume    = {99},
  publisher = {Springer},
  address   = {Cham},
  year      = {2021},
  doi       = {10.1007/978-3-030-61871-1}
}

@book{cover2006elements,
  author    = {Thomas M. Cover and Joy A. Thomas},
  title     = {Elements of Information Theory},
  edition   = {2},
  publisher = {Wiley-Interscience},
  address   = {Hoboken, NJ},
  year      = {2006},
  doi       = {10.1002/047174882X}
}

@article{ho2020robust,
  author  = {Matthew Ho and Mile Gu and Thomas J. Elliott},
  title   = {Robust inference of memory structure for efficient quantum modelling of stochastic processes},
  journal = {Physical Review A},
  volume  = {101},
  pages   = {032327},
  year    = {2020},
  doi     = {10.1103/PhysRevA.101.032327}
}

@article{yang2025dimension,
  author  = {Chengran Yang and Marta Florido-Llin{\`a}s and Mile Gu and Thomas J. Elliott},
  title   = {Dimension reduction in quantum sampling of stochastic processes},
  journal = {npj Quantum Information},
  volume  = {11},
  pages   = {34},
  year    = {2025},
  doi     = {10.1038/s41534-025-00978-2}
}

@article{sundar2026quantum,
  author  = {Rishi Sundar and Thomas J. Elliott},
  title   = {Quantum dimension reduction of hidden {M}arkov models},
  journal = {Physical Review A},
  volume  = {113},
  number  = {6},
  pages   = {062461},
  year    = {2026},
  doi     = {10.1103/plt9-cm1x}
}

@article{zonnios2025quantum,
  author  = {Magdalini Zonnios and Alec J. P. Boyd and Felix C. Binder},
  title   = {Quantum generation of stochastic processes: Spectral invariants and memory bounds},
  journal = {New Journal of Physics},
  volume  = {27},
  number  = {6},
  pages   = {064507},
  year    = {2025},
  doi     = {10.1088/1367-2630/addc10}
}

@misc{riechers2025identifiability,
  author        = {Paul M. Riechers and Thomas J. Elliott},
  title         = {Identifiability and minimality bounds of quantum and post-quantum models of classical stochastic processes},
  year          = {2025},
  eprint        = {2509.03004},
  archiveprefix = {arXiv},
  primaryclass  = {quant-ph},
  doi           = {10.48550/arXiv.2509.03004}
}

@article{garner2017provably,
  author  = {Andrew J. P. Garner and Qing Liu and Jayne Thompson and Vlatko Vedral and Mile Gu},
  title   = {Provably unbounded memory advantage in stochastic simulation using quantum mechanics},
  journal = {New Journal of Physics},
  volume  = {19},
  pages   = {103009},
  year    = {2017},
  doi     = {10.1088/1367-2630/aa82df}
}

@article{riechers2021fraudulent,
  author  = {Riechers, Paul M. and Crutchfield, James P.},
  title   = {Fraudulent white noise: Flat power spectra belie arbitrarily complex processes},
  journal = {Phys. Rev. Research},
  volume  = {3},
  pages   = {013170},
  year    = {2021},
  doi     = {10.1103/PhysRevResearch.3.013170}
}

@article{thompson2018causal,
  author  = {Jayne Thompson and Andrew J. P. Garner and John R. Mahoney and James P. Crutchfield and Vlatko Vedral and Mile Gu},
  title   = {Causal Asymmetry in a Quantum World},
  journal = {Physical Review X},
  volume  = {8},
  pages   = {031013},
  year    = {2018},
  doi     = {10.1103/PhysRevX.8.031013}
}

@article{vanerven2014renyi,
  author  = {Tim {van Erven} and Peter Harremo{\"e}s},
  title   = {R{\'e}nyi Divergence and {K}ullback--{L}eibler Divergence},
  journal = {IEEE Transactions on Information Theory},
  volume  = {60},
  number  = {7},
  pages   = {3797--3820},
  year    = {2014},
  doi     = {10.1109/TIT.2014.2320500}
}

@article{audenaert2007a,
 author={Koenraad M. R. Audenaert},
 title={A sharp continuity estimate for the von Neumann entropy},
 journal={Journal of Physics A: Mathematical and Theoretical},
 volume={40}, pages={8127--8136}, year={2007},
 doi={10.1088/1751-8113/40/28/S18}
}

@article{crutchfield2009time,
 author={James P. Crutchfield and Christopher J. Ellison and John R. Mahoney},
 title={Time's Barbed Arrow: Irreversibility, Crypticity, and Stored Information},
 journal={Physical Review Letters}, volume={103},pages={094101},year={2009},
 doi={10.1103/PhysRevLett.103.094101}
}

@article{mahoney2011how,
 author={John R. Mahoney and Christopher J. Ellison and James P. Crutchfield},
 title={How hidden are hidden processes? A primer on crypticity and entropy convergence},
 journal={Journal of Physics A: Mathematical and Theoretical},volume={44},pages={155101},year={2011},
 doi={10.1088/1751-8113/44/15/155101}
}

@article{crutchfield2012between,
 author={James P. Crutchfield},title={Between order and chaos},
 journal={Nature Physics}, volume={8},pages={17--24},year={2012},
 doi={10.1038/nphys2190}
}

@article{elliott2020extreme,
 author={Thomas J. Elliott and Chengran Yang and Felix C. Binder and Andrew J. P. Garner and Jayne Thompson and Mile Gu},
 title={Extreme Dimensionality Reduction with Quantum Modeling},
 journal={Physical Review Letters}, volume={125}, pages={260501}, year={2020},
 doi={10.1103/PhysRevLett.125.260501}
}

@article{ghafari2019dimensional,
 author={Farzad Ghafari and Nora Tischler and Jayne Thompson and Mile Gu and Lynden K. Shalm and Varun B. Verma and Sae Woo Nam and Raj B. Patel and Howard M. Wiseman and Geoff J. Pryde},
 title={Dimensional Quantum Memory Advantage in the Simulation of Stochastic Processes},
 journal={Physical Review X},volume={9},pages={041013},year={2019},
 doi={10.1103/PhysRevX.9.041013}
}

@article{ghafari2019interfering,
 author={Farzad Ghafari and Nora Tischler and Carlo {Di Franco} and Jayne Thompson and Mile Gu and Geoff J. Pryde},
 title={Interfering trajectories in experimental quantum-enhanced stochastic simulation},
 journal={Nature Communications},volume={10},pages={1630},year={2019},
 doi={10.1038/s41467-019-08951-2}
}

@article{rabiner1989a,
  author={Lawrence R. Rabiner},
  title={A tutorial on hidden {M}arkov models and selected applications in speech recognition},
  journal={Proceedings of the IEEE},volume={77},pages={257--286},year={1989},
  doi={10.1109/5.18626}
}

@article{eddy1996hidden,
  author={Sean R. Eddy}, title={Hidden {M}arkov models},
  journal={Current Opinion in Structural Biology},volume={6},pages={361--365},year={1996},
  doi={10.1016/S0959-440X(96)80056-X}
}

@book{norris1998markov,
  author    = {J. R. Norris},
  title     = {Markov Chains},
  publisher = {Cambridge University Press},
  address   = {Cambridge},
  year      = {1998}
}

@book{vankampen2007stochastic,
  author    = {N. G. van Kampen},
  title     = {Stochastic Processes in Physics and Chemistry},
  edition   = {3rd},
  publisher = {Elsevier},
  address   = {Amsterdam},
  year      = {2007}
}

@article{noe2009constructing,
  author = {Frank No{\'e} and Christof Sch{\"u}tte and Eric Vanden-Eijnden and Lothar Reich and Thomas R. Weikl},
  title = {Constructing the equilibrium ensemble of folding pathways from short off-equilibrium simulations},
  journal = {Proceedings of the National Academy of Sciences}, volume = {106},
  pages = {19011--19016}, year = {2009}, doi = {10.1073/pnas.0905466106}
}

@article{prinz2011markov,
  author = {Jan-Hendrik Prinz and Hao Wu and Marco Sarich and Bettina Keller and Martin Senne and Martin Held and John D. Chodera and Christof Sch{\"u}tte and Frank No{\'e}},
  title = {Markov models of molecular kinetics: Generation and validation},
  journal = {The Journal of Chemical Physics}, volume = {134}, pages = {174105},
  year = {2011}, doi = {10.1063/1.3565032}
}

@article{pande2010everything,
  author = {Vijay S. Pande and Kyle Beauchamp and Gregory R. Bowman},
  title = {Everything you wanted to know about {Markov} state models but were afraid to ask},
  journal = {Methods}, volume = {52}, pages = {99--105},
  year = {2010}, doi = {10.1016/j.ymeth.2010.06.002}
}

@article{hamilton1989a,
  author = {James D. Hamilton},
  title = {A New Approach to the Economic Analysis of Nonstationary Time Series and the Business Cycle},
  journal = {Econometrica}, volume = {57}, pages = {357--384}, year = {1989}
}

@article{eddy1998profile,
  author = {Sean R. Eddy}, title = {Profile hidden {Markov} models},
  journal = {Bioinformatics}, volume = {14}, pages = {755--763},
  year = {1998}, doi = {10.1093/bioinformatics/14.9.755}
}

@article{hsu2012a,
  author = {Daniel Hsu and Sham M. Kakade and Tong Zhang},
  title = {A spectral algorithm for learning hidden {Markov} models},
  journal = {Journal of Computer and System Sciences}, volume = {78},
  pages = {1460--1480}, year = {2012}, doi = {10.1016/j.jcss.2011.12.025}
}

@book{kantz2003nonlinear,
  author = {Holger Kantz and Thomas Schreiber},
  title = {Nonlinear Time Series Analysis}, edition = {2nd},
  publisher = {Cambridge University Press}, address = {Cambridge}, year = {2003}
}

@article{baum1970a,
  author = {Leonard E. Baum and Ted Petrie and George Soules and Norman Weiss},
  title = {A Maximization Technique Occurring in the Statistical Analysis of Probabilistic Functions of {Markov} Chains},
  journal = {The Annals of Mathematical Statistics}, volume = {41}, pages = {164--171}, year = {1970}
}

@article{wu2023implementing,
 author={Kang-Da Wu and Chengran Yang and Ren-Dong He and Mile Gu and Guo-Yong Xiang and Chuan-Feng Li and Guang-Can Guo and Thomas J. Elliott},
 title={Implementing quantum dimensionality reduction for non-Markovian stochastic simulation},
 journal={Nature Communications}, volume={14}, pages={2624}, year={2023}, doi={10.1038/s41467-023-37555-0}
}

@article{elliott2018superior,
 author={Thomas J. Elliott and Mile Gu},
 title={Superior memory efficiency of quantum devices for the simulation of continuous-time stochastic processes},
 journal={npj Quantum Information}, volume={4}, pages={18}, year={2018}, doi={10.1038/s41534-018-0064-4}
}

@article{elliott2019memory,
 author={Thomas J. Elliott and Andrew J. P. Garner and Mile Gu},
 title={Memory-efficient tracking of complex temporal and symbolic dynamics with quantum simulators},
 journal={New Journal of Physics}, volume={21}, pages={013021}, year={2019}, doi={10.1088/1367-2630/aaf824}
}

@article{elliott2022quantum,
 author={Thomas J. Elliott and Mile Gu and Andrew J. P. Garner and Jayne Thompson},
 title={Quantum Adaptive Agents with Efficient Long-Term Memories},
 journal={Physical Review X}, volume={12}, pages={011007}, year={2022}, doi={10.1103/PhysRevX.12.011007}
}
\end{document}